# Self-consistent calculation of exciton binding energy and radiative decay time in CdSe/ZnTe type-II core/shell quantum dots

M. Kria[1*], A. Radu[2], E. Feddi[3]

[1]Laboratoire de Matière Condensée et Sciences Interdisciplinaires « Unité de Recherche Labellisée CNRST » URL-CNRST-17, Faculté des Sciences, Mohammed V University in Rabat, Morocco

[2]Department of Physics, National University of Science and Technology POLITEHNICA Bucharest, 313 Splaiul Independenței, Bucharest, RO-060042, Romania

[3]School of Applied and Engineering Physics, Mohammed VI Polytechnic University, Ben Guerir, 43150, Morocco

*Corresponding author: mohamedkria1@gmail.com

## Abstract

The difficulty in accurately calculating the recombination energy of electron/hole pairs confined in nanostructures is notorious. The main reason is the multi-dimensional spatial character of the excitonic interaction Hamiltonian. In this study we address the exciton problem in spherical core/shell quantum dots using an axisymmetric finite element model and a self-consistent iterative procedure. The excitonic binding energy and radiative recombination time were estimated based on the radii of the two semiconductor layers. The determining role of type-II confinement on the excitonic interaction in such structures is highlighted. The advantages and limitations of the self-consistent method are also discussed. The method presented here can be extended to any nanostructure with axial symmetry and without external fields or with fields applied along the direction of the symmetry axis.

## 1. Introduction

In addition to fundamental theoretical interest, the study of semiconductor nanostructures is crucial for optoelectronic experiments and applications. Optical excitation of a semiconductor induces the creation of electron-hole pairs subjected to attractive Coulomb interactions leading to bound states. For these states, the total energy of the electron-hole couple is smaller than the sum of the individual energies; therefore, the absorption energy threshold is below the bandgap. Particularly interesting phenomena are observed in low-dimensional semiconductors owing to the interplay between structural confinement, Coulomb interaction, and external fields. The excitonic effect may be strongly enhanced by the confinement of particles and has a direct impact on the radiative properties. Theoretical models of excitons in low-dimensional semiconductors are ideal contexts for combining various physical concepts [1]. They involve discrete and continuous quantum states, interactions between particles, quantum transitions and resonance processes, interactions with external fields, and spectral properties of absorbed/emitted radiation [2]. Among nanostructures, quantum dots (QDs) have been a very attractive topic in recent decades owing to their distinctive physical properties [3-8].

Numerous authors have investigated excitons in semiconductor QDs of simple or core/shell types in the absence or presence of external fields. Szafran *et al* studied excitons in an exactly solvable model of vertically coupled QDs in the presence of an external electric field [9]. Sidor *et al* reported an experimental and theoretical study of the magnetic field dependence of excitonic states in GaAs/AlGaAs QDs [10]. Meulenberg *et al* determined the exciton binding energy in CdSe QDs using X-ray spectroscopy [11]. Using time-resolved photoluminescence spectroscopy, Ivanov *et al* analyzed the single- and multi-exciton emission energies and decay dynamics of CdS/ZnSe core/shell nanocrystals [12]. Huo *et al* demonstrated the creation of a light-hole exciton ground state by applying elastic stress to a QD [13]. The ground state energies and behavior of correlated and non-correlated electron-hole pairs in CdSe/ZnSe and InAs/InP type-I core/shell spherical QDs were investigated by Zouitine *et al* [14]. Toscano-Negrette *et al* investigated the effects of external fields on the electronic and optical properties of ZnTe/CdSe and CdSe/ZnTe spherical quantum dots [15]. A special category of QDs is that with type-II confinement, in which the electrons and holes are located in different volumes of the nanostructure. This particularity has a major influence on the electronic properties and excitonic interactions, as numerous theoretical and experimental studies have shown. Janssens *et al* investigated an exciton in a type-II quantum disk with hard walls, with and without an axial magnetic field. They also considered a system of two vertically coupled QDs [16]. The optical properties of type-II band-engineered core/shell QDs of CdTe/CdSe and CdSe/ZnTe were investigated by Kim *et al* [17]. Madureira *et al* calculated the electronic structure of type-II InP/GaAs QDs by considering a three-dimensional (3-D) geometry including the wetting layer and electron-hole interaction [18]. Sierra-Ortega *et al* studied the size effect and influence of an external magnetic field on the exciton ground state in type-II self-assembled QDs [19]. Klenovský *et al* theoretically and experimentally studied the multi-particle structure of type-II QDs [20]. Chafai *et al* theoretically examined the binding energy of an exciton inside a CdSe/ZnTe core/shell spherical QD [21]. Naifar *et al* considered the effect of nanostructure size on the electronic and optical properties of type-II CdSe/ZnTe core shell QDs [22]. Koç *et al* investigated the electronic and optical properties of a single exciton, a biexciton, and positively and negatively charged excitons in CdSe/CdTe-based multi-shell type-II QDs [23]. Nandan and Mehata proposed a theoretical interpretation of the switch from type-I to type-II excitons in CdSe/CdS core/shell QDs [24]. Holovatsky *et al* studied the effect of an electric field on the energy structure and interband electron quantum transitions in type-II CdSe/ZnTe and ZnTe/CdSe spherical QDs [25]. A theoretical study describing electron and hole positioning in two different type-II core/shell QDs (CdSe/ZnTe and CdSe/CdTe) considering the core and shell sizes was recently reported by Aghoutane *et al* [26]. Some studies in the field used self-consistent calculation methods for excitons in QDs [16, 27, 28]. Janssens *et al* used the self-consistent method in a theoretical investigation of the influence of strain on exciton properties in two and three self-assembled, vertically-coupled InP/GaInP dots [29]. Williams *et al* presented theoretical calculations of the variation in exciton energies in truncated conical InGaN QDs in a GaN matrix with dot size and indium composition [30]. Șahin *et al* developed and demonstrated an efficient self-consistent calculation schema that computes the electronic structure and optical properties of a single exciton in a spherical QD with an interacting pair of electron and hole wave functions [31]. Hellström and Fu studied the optical excitation of a QD by a self-consistent solution of the time-dependent Schrödinger equation (SE) coupled to Maxwell’s equations, using the finite-difference time domain method [32]. Other relevant articles concerning experimental study of core/shell nanomaterials are discussed in Ref. [21].

Although continuous progress and achievements in this field have been made for decades, there are still aspects related to the calculation methods that can be clarified and improved. Important reasons for this are the development of numerical methods and the reduction of computer calculation times, which are essential for the direct numerical approach of low-dimensional structures. In this work, we present a self-consistent method to approach exciton in 3-D quantum structures with rotational symmetry. We used two analogous two-dimensional (2-D) axisymmetric finite element method (FEM) models, one for the electron and the other for the hole, to solve the SEs with Coulomb interaction terms in a spherical core/shell QD. Different effective masses of the particles in the core and shell were considered. In the first step, non-interacting electron and hole problems are solved independently to generate the starting ground-level energies and probability densities for the subsequent self-consistent calculation. The numerical energy results of the initial step were cross-checked using semi-analytical solutions. Then for each following step the electron model uses the previous probability density of the hole as an input for the recalculation of the modified confinement. Reciprocally, the hole model imports the previous electron density of probability. Both FEM models export the updated probability densities, and the process continues repetitively until the self-consistency predefined condition is satisfied. Convergence within $1\ \mu\mathrm{eV}$ of the electron and hole energy sequences usually occurs after 3-5 iterations. Using the final iteration results for different values of the core and shell radii, we study how the geometry of the core/shell nanostructure affects the localization probabilities of the electron and hole, the excitonic interaction, and the related radiative properties of the QD. Our results regarding excitonic energy are qualitatively similar to those obtained by a different, variational approach in Ref. [21]. We also discuss the critical core radii of the electron and hole and the practical criteria that determine type-II confinement, specific to the separation of the electron in the core and the hole in the shell.

The remainder of this paper is organized as follows. Section 2 presents the theoretical model. In Section 3, we discuss the numerical results and the relevant phenomenological aspects. The findings are summarized in Section 4. The Appendix includes useful semi-analytical solutions.

## 2. Theory

The nanostructures of the CdSe/ZnTe type, immersed in a material with a wide band gap (cvasi-infinite confinement), are considered spherical, with a core of radius $R_c$ and a concentric shell of outer radius $R_s$, as shown in Fig. 1a. According to the ratio of $R_c$ to $R_s$, such heterostructures usually present type-II confinement, that is, the electron is confined mostly in the core and the hole mostly in the shell.

The effective mass approximation is difficult to justify rigorously in semiconductor nanodots. However, it is frequently used because the predicted theoretical results are often in good agreement with the experimental results. Because the core/shell QD has spherical symmetry, the effective masses and confining potentials of the electron $(e)$ and hole $(h)$ are functions only of their distances with respect to the symmetry center:

$${m^*}_e(\boldsymbol{\rho_e}) = {m^*}_e^{CdSe} + \left({m^*}_e^{ZnTe} - {m^*}_e^{CdSe}\right)H(|\boldsymbol{\rho_e}| - R_c), \tag{1a}$$

$$m^*{}_h(\boldsymbol{\rho_h}) = m^{*CdSe}_{\ h} + \left(m^{*ZnTe}_{\ h} - m^{*CdSe}_{\ h}\right)H(|\boldsymbol{\rho_h}| - R_c); \tag{1b}$$

$$V_e(\boldsymbol{\rho_e}) = V_{0,e}H(|\boldsymbol{\rho_e}| - R_c), \tag{2a}$$

$$V_h(\boldsymbol{\rho_h}) = V_{0,h}H(R_c - |\boldsymbol{\rho_h}|), \tag{2b}$$

where $|\boldsymbol{\rho_e}|, |\boldsymbol{\rho_h}| \in [0, R_s]$, $H$ is the Heaviside step function, and $V_{0e}$ and $V_{0h}$ are the conduction- and valence-band discontinuities at the core/shell spherical interface, respectively (Fig. 1b).

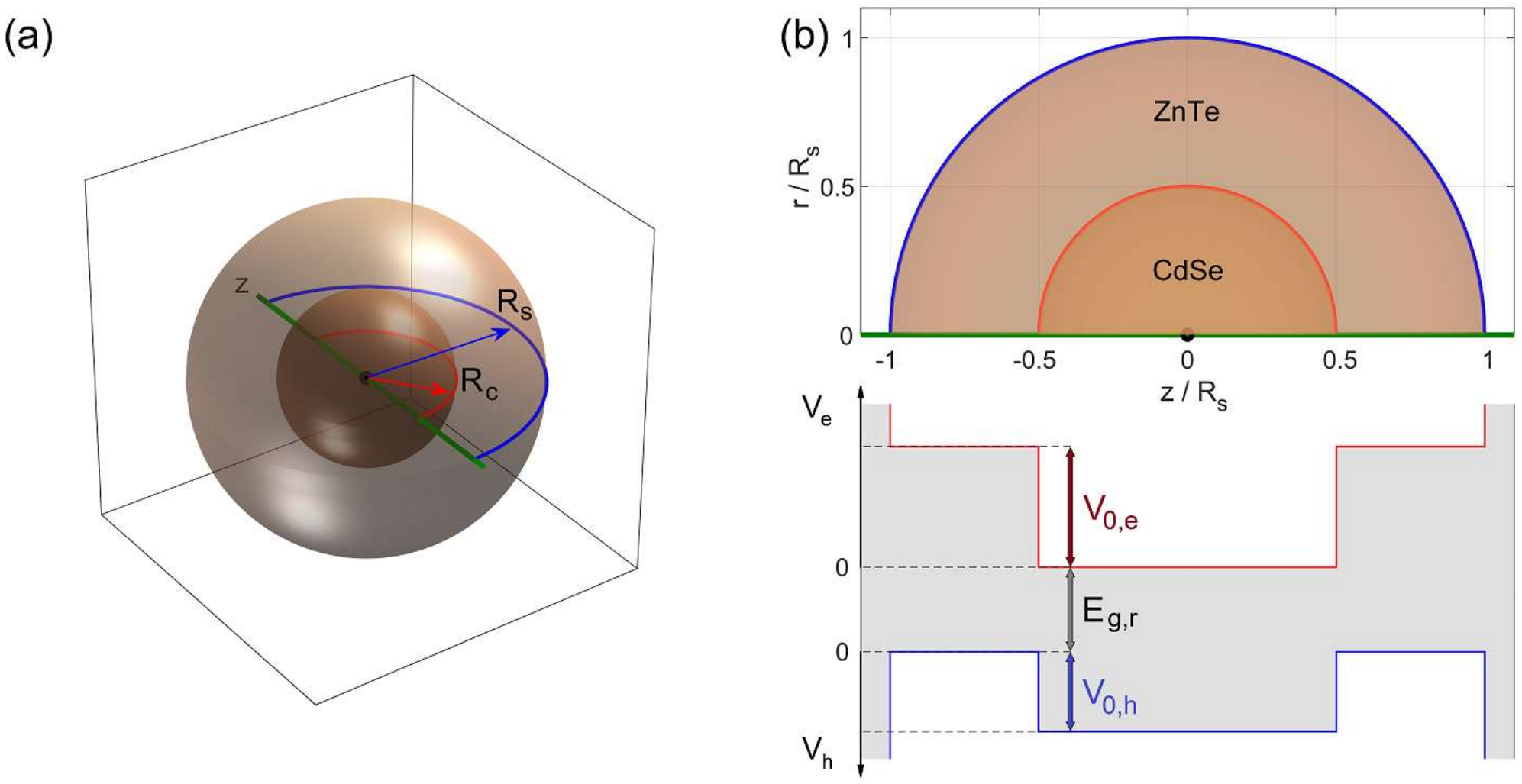

**Figure 1.** a) Core/shell spherical QD; b) Energy band diagram along the diameter of the dot: $V_{o,e}$ and $V_{o,h}$ are the confinement depths of the core and shell, respectively, and $E_{g,r}$ is the reference energy gap of the core/shell QD.

The confined Wannier-Mott exciton $(X)$ can generally be described by a six-dimensional SE [1, 9, 26, 33]:

$$\left\{-\frac{\hbar^2}{2}\left[\nabla_{\mathrm{e}}\left(\frac{1}{m^*{}_e(\boldsymbol{\rho_e})}\nabla_{\mathrm{e}}\right) + \nabla_{\mathrm{h}}\left(\frac{1}{m^*{}_h(\boldsymbol{\rho_h})}\nabla_{\mathrm{h}}\right)\right] + V_e(\boldsymbol{\rho_e}) + V_h(\boldsymbol{\rho_h}) - \frac{e_0{}^2}{\bar{\varepsilon}_r|\boldsymbol{\rho_e} - \boldsymbol{\rho_h}|}\right\}\psi_X(\boldsymbol{\rho_e}, \boldsymbol{\rho_h}) = E_X\psi_X(\boldsymbol{\rho_e}, \boldsymbol{\rho_h}), \tag{3}$$

where $\hbar$ is the reduced Planck constant, $e_0{}^2 = e^2/(4\pi\varepsilon_0)$ ($e$ is the elementary charge and $\varepsilon_0$ is the vacuum permittivity), $\bar{\varepsilon_r} = (R_c/R_s)^3\varepsilon_{r,CdSe} + [1 - (R_c/R_s)^3]\varepsilon_{r,ZnTe}$ is the volume-weighted average relative permittivity, and $\psi_X(\boldsymbol{\rho_e}, \boldsymbol{\rho_h}) = \psi_e(\boldsymbol{\rho_e})\psi_h(\boldsymbol{\rho_h})$ is the exciton state function.

In the weakest approximation of non-correlated electron-hole pairs, the Coulomb interaction term of the Hamiltonian is neglected, and Eq. (3) decouples into separate electron/hole problems. The non-interacting ground states of electrons and holes are referred by the upper index “0” (step 0 of the self-consistent calculation) and can be obtained by solving the single-particle SEs:

$$\left\{-\frac{\hbar^2}{2}\nabla_{\mathrm{e}}\left(\frac{1}{m^*{}_e(\boldsymbol{\rho_e})}\nabla_{\mathrm{e}}\right) + V_e(\boldsymbol{\rho_e})\right\}\psi_e^{(0)}(\boldsymbol{\rho_e}) = E_e^{(0)}\psi_e^{(0)}(\boldsymbol{\rho_e}); \tag{4a}$$

$$\left\{-\frac{\hbar^2}{2}\nabla_{\mathrm{h}}\left(\frac{1}{m^*{}_h(\boldsymbol{\rho_h})}\nabla_{\mathrm{h}}\right) + V_h(\boldsymbol{\rho_h})\right\}\psi_h^{(0)}(\boldsymbol{\rho_h}) = E_h^{(0)}\psi_h^{(0)}(\boldsymbol{\rho_h}). \tag{4b}$$

Equations (4) have semi-analytical solutions [26]; the transcendental equations providing the energies are given in the Appendix, which we use at this stage to cross-check and validate our fully numerical energy solutions. In this study we used the axisymmetric 2-D FEM to numerically solve Eqs. (4a) and (4b) which determine the electron and hole ground states confined in the core/shell QD. These equations are a particular form of Eqs. (5a) and (5b) introduced below: therefore, they can be solved in the same manner.

The attractive Coulomb interaction modifies the total energy of the electron-hole pair and increases the probability of finding electron and hole at the same position. To account for the electron-hole correlation, we apply a calculation scheme typically used for approximate Hartree-Fock solutions [27, 34]. This approach, originally called the self-consistent field (SCF) method, involves iteratively performing several single-particle calculation steps, starting from step 0, that is, the solutions given by Eq. (4). The electron and hole energies and wave functions of the current step $k \geq 1$ are calculated by considering the probability densities of the particles from the previous step $k - 1$ [27]:

$$\left\{-\frac{\hbar^2}{2}\nabla_{\mathrm{e}}\left(\frac{1}{{m^*}_e(\boldsymbol{\rho_e})}\nabla_{\mathrm{e}}\right)+V_e(\boldsymbol{\rho_e})-\frac{{e_0}^2}{\bar{\varepsilon}_r}\int_D\frac{\left|\psi_h^{(k-1)}(\boldsymbol{\rho_h})\right|^2}{|\boldsymbol{\rho_e}-\boldsymbol{\rho_h}|}d\boldsymbol{\rho_h}\right\}\psi_e^{(k)}(\boldsymbol{\rho_e})=E_e^{(k)}\psi_e^{(k)}(\boldsymbol{\rho_e}); \tag{5a}$$

$$\left\{-\frac{\hbar^2}{2}\nabla_{\mathrm{h}}\left(\frac{1}{{m^*}_h(\boldsymbol{\rho_h})}\nabla_{\mathrm{h}}\right)+V_h(\boldsymbol{\rho_h})-\frac{{e_0}^2}{\bar{\varepsilon}_r}\int_D\frac{\left|\psi_e^{(k-1)}(\boldsymbol{\rho_e})\right|^2}{|\boldsymbol{\rho_e}-\boldsymbol{\rho_h}|}d\boldsymbol{\rho_e}\right\}\psi_h^{(k)}(\boldsymbol{\rho_h})=E_h^{(k)}\psi_h^{(k)}(\boldsymbol{\rho_h}), \tag{5b}$$

where D refers to the dot spatial domain bounded by the sphere of radius $R_s$.

For a non-symmetrical QD of any shape, the volume integrals in Eqs. (5a) and (5b) must be evaluated for each position $\boldsymbol{\rho_e}$ of the electron and $\boldsymbol{\rho_h}$ of the hole, respectively. This is equivalent to the computational complexity of solving a six-dimensional problem, which is practically prohibitive for the application of the FEM using regular software and hardware. However, if the problem has at least one axial symmetry, as is the case here, the dimensionality of the problem can be reduced to at most five, and we verified that it becomes numerically approachable. In cylindrical coordinates $(r, \varphi, z)$, where $z$ is the coordinate along the symmetry axis, $\varphi$ is the azimuth difference between the electron and the hole, and $r$ is the distance from the symmetry axis, one can exploit the azimuth independence of the ground state electron/hole wave functions. Consequently, Eqs. (5a) and (5b) take on the explicit forms:

$$\left\{-\frac{\hbar^2}{2}\left[\frac{\partial}{\partial z_e}\left(\frac{1}{{m^*}_e(r_e,z_e)}\frac{\partial}{\partial z_e}\right)+\frac{1}{r_e}\frac{\partial}{\partial r_e}\left(\frac{\mathrm{r}}{{m^*}_e(r_e,z_e)}\frac{\partial}{\partial r_e}\right)\right]+V_e(r_e,z_e)\right\}\psi_e^{(k)}(r_e,z_e)\ldots$$

$$-\frac{{e_0}^2}{\bar{\varepsilon}_r}\int_0^{R_s}\left\{\int_{-\sqrt{{R_s}^2-{r_h}^2}}^{+\sqrt{{R_s}^2-{r_h}^2}}\left[\int_0^{2\pi}\frac{\left|\psi_h^{(k-1)}(r_h,z_h)\right|^2 r_h}{\sqrt{(r_e-r_h)^2+4r_e r_h sin^2\frac{\varphi}{2}+(z_e-z_h)^2}}d\varphi\right]dz_h\right\}dr_h\psi_e^{(k)}(r_e,z_e)=E_e^{(k)}\psi_e^{(k)}(r_e,z_e); \tag{6a}$$

$$\left\{-\frac{\hbar^2}{2}\left[\frac{\partial}{\partial z_h}\left(\frac{1}{{m^*}_h(r_h,z_h)}\frac{\partial}{\partial z_h}\right)+\frac{1}{r_h}\frac{\partial}{\partial r_h}\left(\frac{\mathrm{r}}{{m^*}_h(r_h,z_h)}\frac{\partial}{\partial r_h}\right)\right]+V_h(r_h,z_h)\right\}\psi_h^{(k)}(r_h,z_h)\ldots$$

$$-\frac{{e_0}^2}{\bar{\varepsilon}_r}\int_0^{R_s}\left\{\int_{-\sqrt{{R_s}^2-{r_e}^2}}^{+\sqrt{{R_s}^2-{r_e}^2}}\left[\int_0^{2\pi}\frac{\left|\psi_e^{(k-1)}(r_e,z_e)\right|^2 r_e}{\sqrt{(r_e-r_h)^2+4r_e r_h sin^2\frac{\varphi}{2}+(z_e-z_h)^2}}d\varphi\right]dz_e\right\}dr_e\psi_h^{(k)}(r_h,z_h)=E_h^{(k)}\psi_h^{(k)}(r_h,z_h). \tag{6b}$$

These equations are solvable using the FEM, even though they are quite time-consuming for an ordinary computer. The iterative calculation stops upon reaching the self-consistency of the energies with a predefined accuracy $\delta E$, that is, in step $k_c$ (final step), for which $E_e^{(k_c)} - E_e^{(k_c-1)} < \delta E$ and $E_h^{(k_c)} - E_h^{(k_c-1)} < \delta E$.

It should be emphasized that for a centrosymmetric problem such as the present one, the dimensionality of the calculation can be reduced to four, by writing Eqs. (5) in spherical coordinates and using the independence of the ground-state wave functions from both the azimuthal and polar angles. However, we prefer the axisymmetric model so that the equations are not too complicated. In addition, the equations in this work can be straightforwardly applied to more general problems, which present only cylindrical confinement symmetry and, possibly, an applied field along the symmetry axis.

Note that the significance of the “type-II confinement” concept depends on the concrete meaning we assign to the expressions "confined in the core" or "confined in the shell". Two intuitive criteria can be formulated to determine whether the exciton confinement is type-II. However, these criteria are more conventions than rules, and they are not strictly equivalent: i) The weak criterion is based on the energies of the particles: if $E_e < V_{0,e}$ and simultaneously $E_h < V_{0,h}$, then the electron is in a bound state in the core and the hole is in a bound state in the shell [26]. It should be noted that these conditions do not imply a zero probability of locating the electron in the shell or the hole in the core. ii) The strong criterion that we propose is based on wave functions and it appeals to the probabilistic concept of particle localization. We consider that the exciton is type-II if the probability that the electron is confined in the core as the hole is confined in the shell is greater than $50\%$. This probability is calculated as follows:

$$P_{II} = P_{e,core}^{(k_c)} P_{h,shel}^{(k_c)} = 4\pi^2 \int_{core} \left|\psi_e^{(k_c)}(r_e, z_e)\right|^2 r_e dz_e dr_e \int_{shell} \left|\psi_h^{(k_c)}(r_h, z_h)\right|^2 r_h dz_h dr_h. \tag{7}$$

For given $R_s$, the second criterion will be shown to be more restrictive than the first with respect to the range of possible values of $R_c$.

The total exciton energy is approximated by adding a quintuple numerical integral to the sum of the final step energies of the electron and hole [27]. This is a positive compensation Coulomb term given that in the iterative process defined by Eqs. (6) there are two negative Coulomb terms (one for the electron and one for the hole):

$$E_X = E_e^{(k_c)} + E_h^{(k_c)} + \frac{{e_0}^2}{\bar{\varepsilon}_r} \int_D \frac{\left|\psi_e^{(k_c)}(r_e, z_e)\right|^2 \left|\psi_h^{(k_c)}(r_h, z_h)\right|^2}{\sqrt{(r_e - r_h)^2 + 4 r_e r_h sin^2 \frac{\varphi}{2} + (z_e - z_h)^2}} d\varphi dz_e dz_h \, dr_e dr_h. \tag{8}$$

For a centrosymmetric problem the third term in Eq. (8) can be analytically reduced to a quadruple integral.

The exciton binding energy is:

$$E_b = E_e^{(0)} + E_h^{(0)} - E_X. \tag{9}$$

The exciton decay time related to the radiative recombination of the electron-hole pair is estimated by [35, 36]:

$$\tau = \frac{3 m_0 c^3 \hbar^2}{{e_0}^2 \sqrt{\bar{\varepsilon}_r} E_t \bar{E}_P} \left| \int_D \psi_e^{(k_c)}(\boldsymbol{r}) \psi_h^{(k_c)}(\boldsymbol{r}) d^3 \boldsymbol{r} \right|^{-2}, \tag{10}$$

where $m_0$ is the free electron mass, $c$ is the speed of light in vacuum, $E_t = E_{g,r} + E_X$ is the effective optical gap or the interband transition energy [29] ($E_{g,r} = E_{g,ZnTe} - V_{0,e} = E_{g,CdSe} - V_{0,h}$ is the reference energy gap of the core/shell QD, as shown in Fig. 1b; $E_{g,ZnTe}$ and $E_{g,CdSe}$ are the energy gaps of the materials used), and $\bar{E}_P = (R_c/R_s)^3 E_{P,CdSe} + [1 - (R_c/R_s)^3] E_{P,ZnTe}$ is the average Kane energy.

## 3. Results and discussion

For the numerical calculation, we assumed a variable core radius for three shell radii: $R_s = 5, 7.5, 10\ \text{nm}$. The material parameters used here are: ${m^*}_e^{CdSe} = 0.13m_0$, ${m^*}_e^{ZnTe} = 0.15m_0$, ${m^*}_h^{CdSe} = 0.4m_0$, ${m^*}_h^{ZnTe} = 0.2m_0$ [26], $V_{0,e} = 1.27\ \text{eV}$, $V_{0,h} = 0.84\ \text{eV}$, $\varepsilon_{r,CdSe} = 10.6$, $\varepsilon_{r,ZnTe} = 9.7$, $E_{g,CdSe} = 1.75\ \text{eV}$, $E_{g,ZnTe} = 2.18\ \text{eV}$ [25], $E_{P,CdSe} = 21\ \text{eV}$ [31], $E_{P,ZnTe} = 19.1\ \text{eV}$ [37], and $\delta E = 1\ \mu\text{eV}$.

First, the numerical solutions of Eqs. (5) must be analyzed, that is, the case of non-correlated electron-hole pairs. Figure 2 shows the resulting squared wave functions of the electron and the hole in points belonging to the great semidisk of the QD with radius $R_s = 5\ \text{nm}$, for different values of the core radius $R_c$. Because the order of magnitude of the probability density of the electron varies drastically from $R_c = 1\ \text{nm}$ to $R_c = 4\ \text{nm}$, we resorted to representing the cube root of this quantity for graphic purposes. For $R_c = 0$ (Fig. 2a) we have the case of a simple ZnTe QD with type-I confinement. The probability densities of the two particles were practically coincident, with a central maximum and canceling out on the dot surface. For $R_c = 0.5\ \text{nm}$ (Fig. 2b), two protrusions of the probability density were formed in the central area, increasing for the electron and decreasing for the hole. In the next two plots (Fig. 2c for $R_c = 0.75\ \text{nm}$ and Fig. 2d for $R_c = 1\ \text{nm}$), the central electron density shows a significant increase in amplitude, while the central hole density deepens slowly, both widening in accordance with the increase in the core radius. These behaviors are explained by the gradual retreat of the electron in the core and the hole in the shell, that is, in the volumes of deeper confinement. In the Figs. from 2e to 2i, i.e. from $R_c = 1.5\ \text{nm}$ to $3.5\ \text{nm}$, respectively, a broadening and decrease in central amplitude of the probability density of the electron is observed, in parallel with a slight enhance and a broadening of the central void in the probability density of the hole. The electron and hole are radially drawn increasingly apart by the increase in $R_c$ values. The hole progressively leaves the core and takes on the appearance of a spherical shell that gradually thins. The maximum probability density of the electron continues to decrease slowly in the plots that follow (Figs. 2j-2l). For $R_c = 4\ \text{nm}$ (Fig. 2j), a difference from the previous plots was observed regarding the central minimum of the probability density of the hole, which started to increase. This indicates that the shell becomes so thin that the hole is squeezed back into the core. Indeed, moving on to the next case $R_c = 4.25\ \text{nm}$ (Fig. 2k), there is a swift transition towards a behavior with a central maximum of the hole density. The maximum is more flattened than that of the electron, but the hole clearly passes into the core, and the confinement becomes again type-I. This re-entrant behavior of the hole is enhanced for $R_c = 4.5\ \text{nm}$ (Fig. 2l) to the point where the appearance of the hole density is almost similar to that of the electron. For $R_c = 5\ \text{nm}$ a simple dot-type configuration was obtained again, as shown in Fig. 2a, with the difference that the material is CdSe instead of ZnTe. We have not plotted this case because it looks the same as the first.

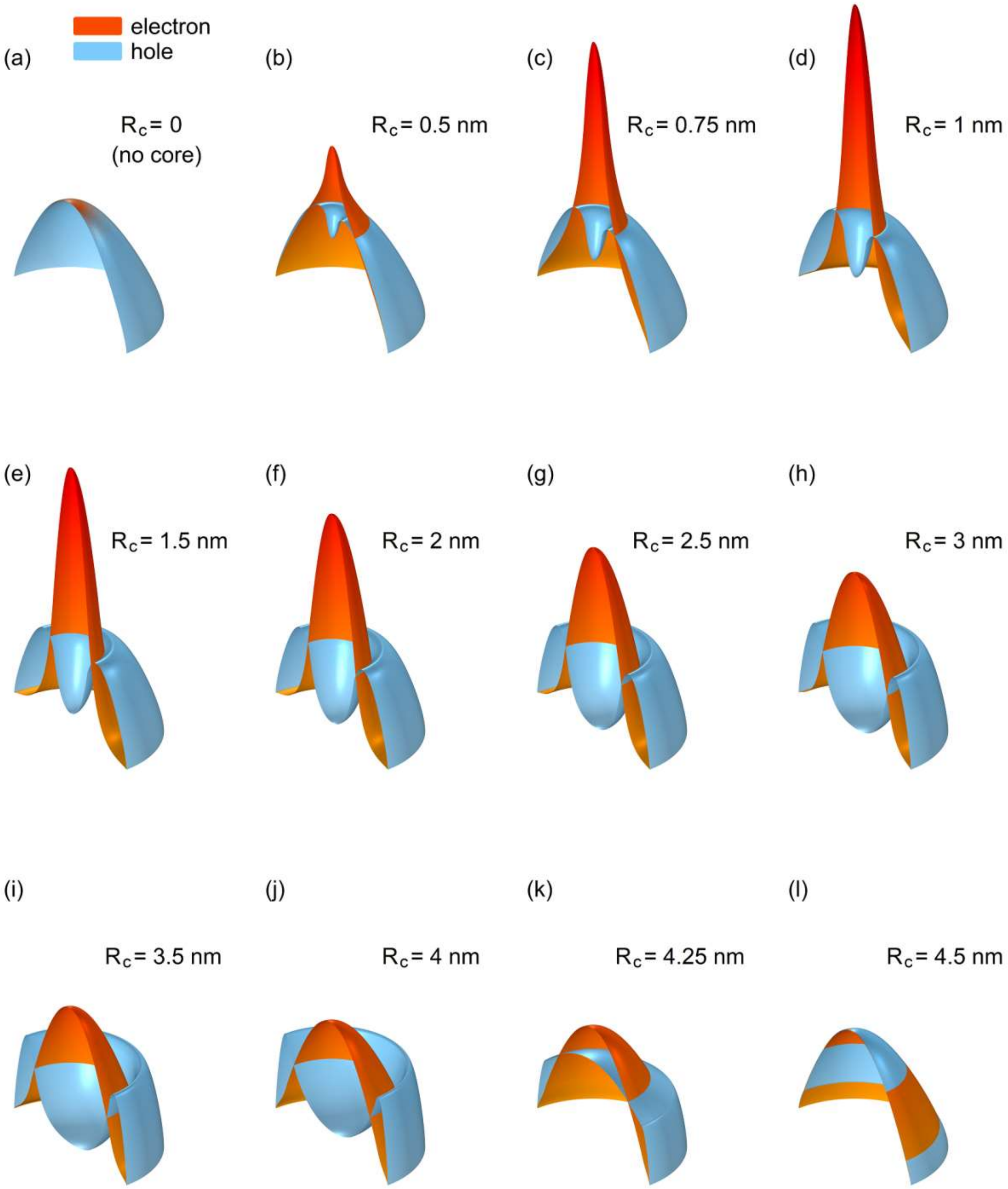

**Figure 2.** Cube root of the probability density of the non-interacting electron and hole as a function of position inside the great semicircle of the dot, for $R_s = 5$ nm and various $R_c$ values.

All probability densities presented in Fig. 2 were calculated using the FEM with a 2-D axisymmetric model [38]. The electron and hole energies corresponding to these cases are listed in Table I, along with the values provided by the semi-analytical solution of the individual problems for electron and hole (except for $R_c = 0$ and $5$ nm, where the solutions of the simple spherical QD are fully analytical with closed-form expressions). The transcendental equations that give the energies are provided in the Appendix and are based on Ref. [26]. We performed this comparison in step 0 to reveal the validity and accuracy of the finite element model used. We presented the results to seven decimal places, rounded to the nearest for the last digit. For the electron the maximum error of the numerical method was $+1.2\ \mu\text{eV}$, obtained at $R_c = 1$ nm, and for the hole $+0.3\ \mu\text{eV}$, obtained at $R_c = 4$ nm. These cases are close to the binding limits of the electron in the core and the hole in the shell. The energy values presented in Table I allow the establishment of a preliminary range of $R_c$ values for which type-II confinement is expected. However, it should be noted that the Coulomb interaction will decrease the energies compared to the values obtained in step 0, and a subsequent discussion and confirmation will be necessary. To ascertain the type of confinement, we used here a weak criterion based on energies. From the table, it can be deduced that the type-II confinement domain includes the interval $1\ \text{nm} \leq R_c \leq 4\ \text{nm}$.

**Table I.** Non-correlated electron and hole energies for $R_s = 5$ nm and $R_c$ values from Fig. 2. Digits that differ between the analytical and numerical solutions have been colored green and red, respectively. The cases with the biggest difference between methods are written in bold.

| Weak criterion | $R_c$ (nm) | $E_e^{(0)}$ (eV) | | $E_h^{(0)}$ (eV) | |
| --- | --- | --- | --- | --- | --- |
| | | Analytical[•] | Numerical (FEM) | Analytical[•] | Numerical (FEM) |
| ZnTe simple dot | 0 | *1.3702747* | 1.3702747 | *0.0752060* | 0.0752060 |
| $E_e^{(0)} > V_{0,e}$ | 0.5 | 1.3565651 | 1.3565653 | 0.0790065 | 0.0790065 |
| | 0.75 | 1.2773218 | 1.2773227 | 0.0848344 | 0.0848344 |
| Type-II core/shell QD | 1 | **1.0605560** | **1.0605572** | 0.0927740 | 0.0927740 |
| | 1.5 | 0.6663841 | 0.6663848 | 0.1147438 | 0.1147439 |
| | 2 | 0.4416755 | 0.4416758 | 0.1473607 | 0.1473607 |
| | 2.5 | 0.3115717 | 0.3115719 | 0.1974089 | 0.1974089 |
| | 3 | 0.2308811 | 0.2308813 | 0.2792327 | 0.2792328 |
| | 3.5 | 0.1778159 | 0.1778159 | 0.4254382 | 0.4254383 |
| | 4 | 0.1417338 | 0.1417339 | **0.7070499** | **0.7070502** |
| $E_h^{(0)} > V_{0,h}$ | 4.25 | 0.1287005 | 0.1287005 | 0.8587226 | 0.8587228 |
| | 4.5 | 0.1194090 | 0.1194090 | 0.8794089 | 0.8794089 |
| CdSe simple dot | 5 | *0.1157016* | 0.1157016 | *0.8776030* | 0.8776030 |

[•]Note:
Values written in underlined italics are exact analytical solutions given by the formulas:
$E_{e,h}^{(0)} = \pi^2\hbar^2/\left(2{m^*}_{e,h}^{ZnTe}{R_s}^2\right)$ for $R_c = 0$, and $E_{e,h}^{(0)} = \pi^2\hbar^2/\left(2{m^*}_{e,h}^{CdSe}{R_s}^2\right)$ for $R_c = 5$ nm.
All other values in these columns are semi-analytical solutions, obtained with the non-linear equations in the Appendix: Eqs. (A1) and (A2) for the type-II confinement, Eqs. (A3) and (A2) for $E_e^{(0)} > V_{0,e}$, and Eqs. (A1) and (A4) for $E_h^{(0)} > V_{0,h}$.

Next, the iterative calculation scheme given in Eqs. (6) was applied. Self-consistency is achieved after a variable number of steps, $k_c$, depending on the value of $R_c$. We noticed that the convergence of the energy values was faster for the type-II confinement domain, that is, when the electron was spatially separated from the hole and the excitonic binding was weaker. To illustrate this, Table II lists all calculation steps for three selected values of the core radius. It was observed that the predefined accuracy was obtained after five steps for $R_c = 0$ and $R_c = 5$ nm, but after only three steps for $R_c = 2.5$ nm. From this, we can derive the general hypothesis that, with the self-consistent method, the stronger the electron and hole are spatially correlated, the greater the number of steps that ensure convergence with a given accuracy.

**Table II.** The results of the self-consistent calculation for three values of the core radius. The differences between the last two steps are written in bold. All results are rounded to 7 decimal places.

| Step $k$ | $R_c = 0$ (ZnTe simple dot) | | $R_c = 2.5$ nm (CdSe/ZnTe type-II core/shell) | | $R_c = 5$ nm (CdSe simple dot)) | |
| --- | --- | --- | --- | --- | --- | --- |
| | $E_e^{(k)}$(eV) | $E_e^{(k)} - E_e^{(k-1)}$ | $E_e^{(k)}$(eV) | $E_e^{(k)} - E_e^{(k-1)}$ | $E_e^{(k)}$(eV) | $E_e^{(k)} - E_e^{(k-1)}$ |
| 0 | 1.3702747 | - | 0.3115719 | - | 0.1157016 | - |
| 1 | 1.3169330 | -0.0533417 | 0.2711568 | -0.0404151 | 0.0669482 | -0.0487534 |
| 2 | 1.3160525 | -0.0008805 | 0.2709974 | -0.0001594 | 0.0654978 | -0.0014504 |
| 3 | 1.3160025 | -0.0000500 | 0.2709974 | **-0.0000000** | 0.0654319 | -0.0000659 |
| 4 | 1.3159986 | -0.0000039 | - | - | 0.0654223 | -0.0000096 |
| 5 | 1.3159983 | **-0.0000003** | - | - | 0.0654219 | **-0.0000004** |

Table III lists the results obtained for $R_s = 5$ nm and each value of $R_c$. Only initial step 0 and the final step are shown. Along with the energies of the electron and hole, the probabilities of locating the electron in the core and hole in the shell were also calculated. The last column on the right contains their product based on which the strong criterion for determining type-II confinement can be applied. It is observed that if the weak criterion was applied to the energy values after self-consistency, then the cases $R_c = 0.75$ nm and $R_c \geq 4.25$ nm should be included in the domain of type-II confinement, because $E_e^{(5)} < V_{0,e}$ and $E_h^{(5)} < V_{0,h}$, respectively. However, the strong probability-based criterion clearly shows that these cases should not be included, having values of $P_{II}$ much lower than 50%. The strong criterion leads to the same conclusion as the weak criterion applied to uncorrelated electron and hole energies, at least based on this weak discretization of the physically possible range of $R_c$.

**Table III.** Ground state energies and localization probabilities of the electron and hole for $R_s = 5$ nm and multiple values of the core radius, as calculated by FEM. Initial/final steps are for non-interacting/interacting particles. Numerical results are rounded to 3 decimal digits.

| $R_c$ (nm) | Step (initial and final) | Electron | | Hole | | $P_{II}$(%) |
| --- | --- | --- | --- | --- | --- | --- |
| | | $E_e$(eV) | $P_{e,core}$(%) | $E_h$(eV) | $P_{h,shell}$(%) | |
| 0 (ZnTe dot) | 0 | 1.370 | 0 | 0.075 | 100 | 0 |
| | 5 | 1.316 | 0 | 0.021 | 100 | 0 |
| 0.5 | 0 | 1.357 | 1.794 | 0.079 | 99.685 | 1.788 |
| | 5 | 1.302 | 2.009 | 0.024 | 99.615 | 2.001 |
| 0.75 | 0 | 1.277 | 19.708 | 0.085 | 99.385 | 19.587 |
| | 5 | 1.218 | 20.537 | 0.025 | 99.152 | 20.363 |

| | | | | | | | |
|---|---|---|---|---|---|---|---|
| Type-II core/shell QD (Strong criterion) | 1 | 0 | 1.061 | 54.346 | 0.093 | 99.099 | 53.856 |
| | | 4 | 1.002 | 54.483 | 0.033 | 98.730 | 53.791 |
| | 1.5 | 0 | 0.666 | 82.584 | 0.115 | 98.481 | 81.330 |
| | | 3 | 0.616 | 82.576 | 0.062 | 98.147 | 81.046 |
| | 2 | 0 | 0.442 | 91.520 | 0.147 | 97.584 | 89.309 |
| | | 3 | 0.397 | 91.515 | 0.100 | 97.319 | 89.061 |
| | 2.5 | 0 | 0.312 | 95.238 | 0.197 | 96.051 | 91.477 |
| | | 3 | 0.271 | 95.236 | 0.155 | 95.834 | 91.268 |
| | 3 | 0 | 0.231 | 97.069 | 0.279 | 93.075 | 90.347 |
| | | 3 | 0.193 | 97.069 | 0.240 | 92.882 | 90.160 |
| | 3.5 | 0 | 0.178 | 98.102 | 0.425 | 86.127 | 84.492 |
| | | 3 | 0.143 | 98.103 | 0.389 | 85.910 | 84.280 |
| | 4 | 0 | 0.142 | 98.828 | 0.707 | 61.157 | 60.440 |
| | | 3 | 0.108 | 98.833 | 0.672 | 60.303 | 59.599 |
| 4.25 | | 0 | 0.129 | 99.189 | 0.859 | 12.290 | 12.190 |
| | | 5 | 0.082 | 99.246 | 0.813 | 8.957 | 8.889 |
| 4.5 | | 0 | 0.119 | 99.583 | 0.879 | 0.482 | 0.480 |
| | | 5 | 0.068 | 99.629 | 0.829 | 0.343 | 0.342 |
| 5 (CdSe dot) | | 0 | 0.116 | 100 | 0.878 | 0 | 0.000 |
| | | 5 | 0.065 | 100 | 0.828 | 0 | 0.000 |

Core/shell QDs with large outer radii are possible, although they are less common. A comparison between the numerical results obtained for the three different values of the $R_s$ radius considered in this study is presented next. Figure 3 shows the electron and hole energies in the final step of the self-consistent iterative scheme for $R_s = 5, 7.5, 10$ nm and different values of the core radius.

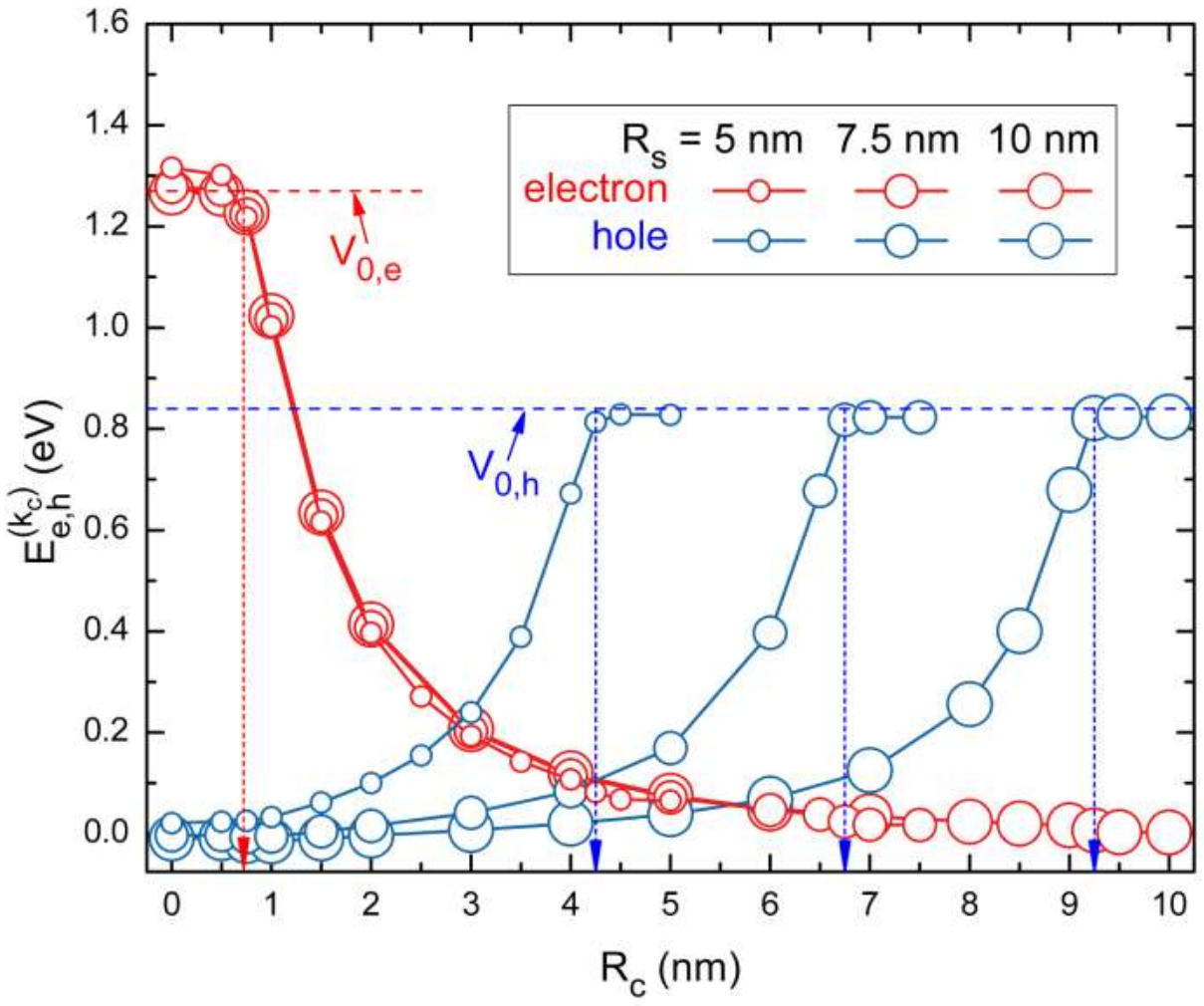

**Figure 3.** Final step of the electron and hole energies for $R_s = 5, 7.5, 10$ nm, as a function of the core radius. The vertical dotted-line arrows point down to the critical radii, according to the graphic variant of the weak confinement criterion.

The curves of the electron energy increase with a decrease in $R_c$ and they have closed upper limits around the $V_{0,e}$ value. These limits are slightly higher for smaller shell radii, which is intuitively due to stronger confinement. Despite the different shell radii, these curves are almost coincident, except for their ends. This graphical overlay of the electron curves occurs because the electron is generally confined to the core; therefore, its energy faintly depends on the radius of the shell. The curves of the hole energies increase with increasing $R_c$ radius and are upper-limited close to the $V_{0,h}$ value, without exceeding it. For the three $R_s$ cases, the upper limits occur at almost the same core radius for the electron and at different values of the core radius for the hole. These values of $R_c$ are indicated by vertical arrows in Fig. 3, and are called the critical radii for electron and hole confinement. In the absence of the interaction between the electron and hole, the critical radii are exactly the values for which the energy of the electron becomes equal to $V_{0,e}$ or the energy of the hole becomes equal to $V_{0,h}$ (see the semi-analytical formulas in the Appendix); that is, the weak type-II confinement criterion is applied. In the case of an electron-hole pair with Coulomb correlation, as shown in Fig. 3, the critical radii should be interpreted more correctly as the values for which the inflection points of the curves are observed, that is, where the upper limitation of the electron and hole energies begins. This can be considered as a graphical variant of the weak confinement criterion.

Figure 4 shows the complete results of the calculation for $R_s = 5$ nm, regarding the quantities of interest in this study, that is, the excitonic binding energy and the excitonic lifetime (the time associated with the electron-hole recombination process). We did not consider $R_c$ values lower than 0.5 nm or higher than 4.5 nm to have physical meaning, but the values obtained for simple dots ($R_c = 0$ and $R_c = 5$ nm) are indicated at the ends of the curves, by isolated symbols.

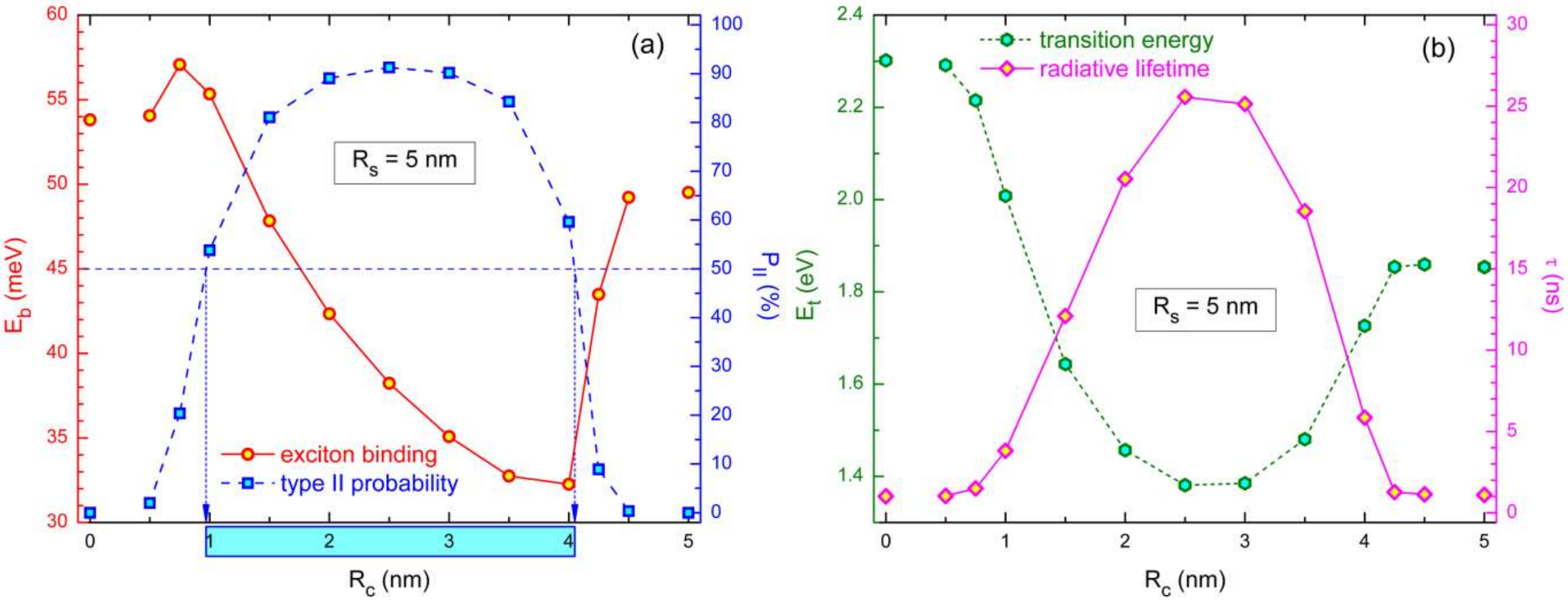

**Figure 4.** Numerical results for $R_s = 5$ nm: a) Exciton binding energy and probability of type-II confinement. The vertical arrows point to the critical radii, according to the strong confinement criterion. b) Interband transition energy and radiative recombination time. The graph lines are bordered at the lowest and highest $R_c$ values for which there is a physical meaning of the core/shell nanostructure.

Figure 4a shows the excitonic binding energy along with the variation in type-II confinement probability $P_{II}$. The probability has a maximum at $R_c = 2.5 \text{ nm}$ and decreases towards small and large $R_c$ values. The binding energy has a local maximum near $R_c = 0.75 \text{ nm}$ and a local minimum near $R_c = 4 \text{ nm}$. Over the entire $R_c$ interval of type-II confinement, the binding energy decreases monotonically. Overall, there was a variation of approximately $25 \text{ meV}$ in the excitonic binding energy when the core radius changed. The rapid increase for $R_c > 4 \text{ nm}$ is due to the abrupt re-entry of the hole into the core and its stronger correlation with the electron, as shown in Fig. 2k. Figure 4b shows the variation in the transition energy with the core radius, along with the variation in the excitonic radiative lifetime. The transition energy has a maximum and the exciton lifetime has a minimum at the $R_c$ value for which the probability of locating the electron in the core and the hole in the shell is maximum. Regarding the transition energy, this behavior is less intuitive because there are two opposing effects. On the one hand, near $R_c = 2.5 \text{ nm}$ the electron-hole pair is spatially separated and therefore less correlated, which tends to slightly increase the transition energy for this core radius. On the other hand, around the same value, the electron and hole have relatively low energies, which conversely increase significantly as the core radius decreases (in the electron case) or increases (in the hole case), as shown in Fig. 3. The latter is the dominant effect explaining the existence in Fig. 4b of the transition energy minimum. Regarding the radiative lifetime, the positioning of the maximum at $R_c = 2.5 \text{ nm}$ is more intuitive because in this configuration the electron and the hole reach the maximum spatial separation and the minimum Coulomb coupling. The exciton lifetime varies between approximately $1 \text{ ns}$ for regular QDs ($R_c = 0$ or $R_c = 5 \text{ nm}$) and approximately $26 \text{ ns}$ for a core/shell type-II QD ($R_c = 2.5 \text{ nm}$).

Revisiting the numerical results in Table II, we see that the largest absolute changes in the electron and hole energies occur in step 1. Moreover, there are studies in which the excitonic energies are approximated by methods equivalent to step 1 from the self-consistent procedure used in this article (see for example Ref. [25]). Therefore, it is relevant to investigate the extent to which the results of the self-consistent multi-step calculation differ from those obtained in a single-step approach. Figure 5 compares the binding energies calculated based on the individual energies and wave functions of the electron and hole after a single-step calculation and after the final step, in agreement with Table III. The higher the binding energy, the greater the difference between the two curves. This means that in the range of $R_c$ where there is a greater spatial separation and weaker interaction between electron and hole, a one-step calculation is closer to the accurate result than in the other cases. In general, the application of a single-step calculation leads to an underestimation of the binding energy, with a variable difference depending on the spatial correlation of the electron-hole pair. In the limits of simple QDs ($R_c = 0$ and $R_c = 5 \text{ nm}$), a single-step approach leads to binding energy values that are approximately $2 \text{ meV}$ lower than the final accurate multi-step results.

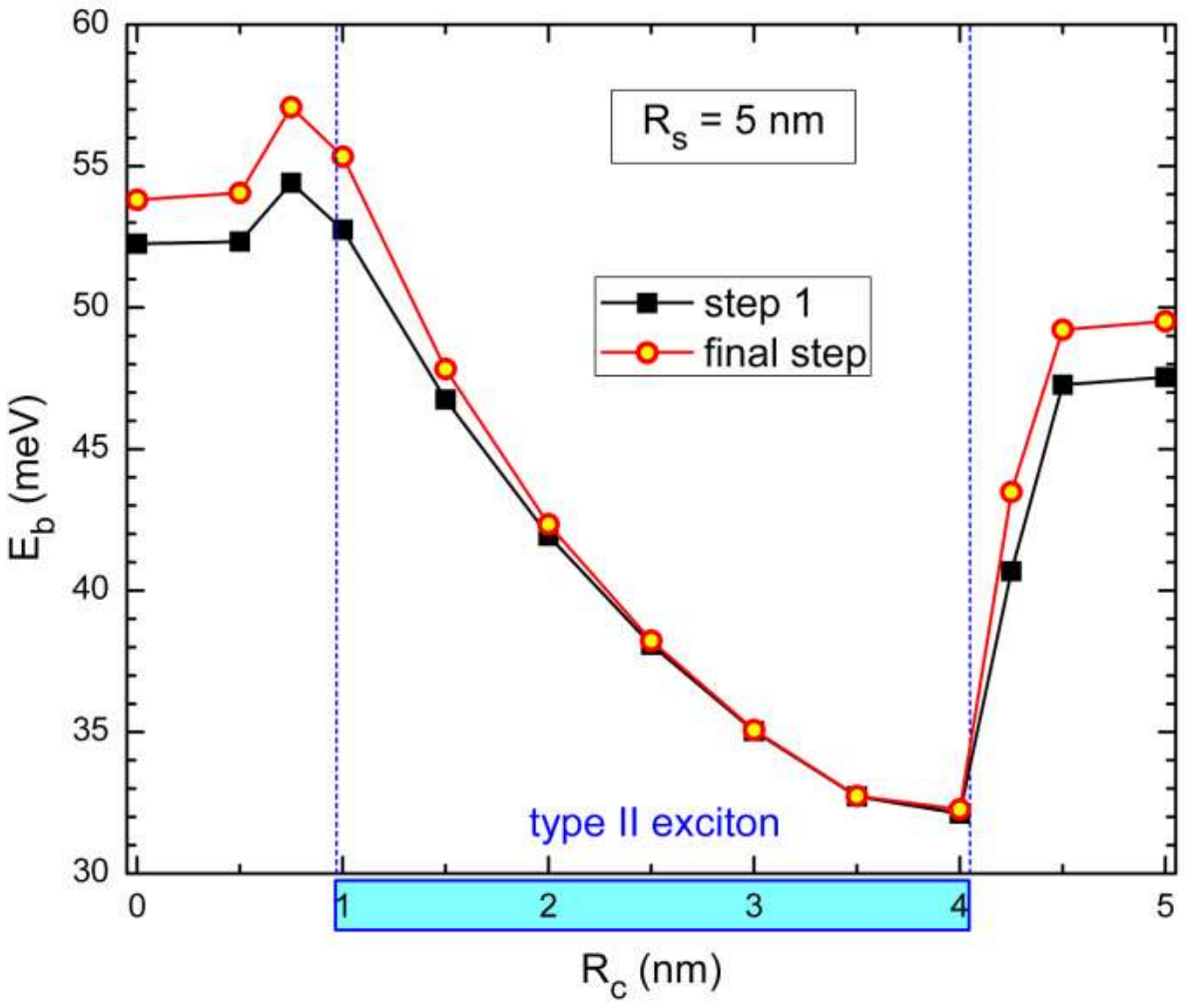

**Figure 5.** Difference between the results of a one-step calculation and the accurate self-consistent calculation, for a core/shell QD with $R_s = 5$ nm.

Figures 6 and 7 show the same set of results as Fig. 4, but for larger QDs, with $R_s = 7.5$ nm and $R_s = 10$ nm, respectively. Qualitatively, the results are similar, but there are quantitative differences: the excitonic binding energies are smaller and the radiative decay times are higher, when the outer size of the QD is larger. Specifically, Figs. 4a, 6a, and 7a show that the maximum exciton binding energies were approximately 57, 41, and 33 meV, and the minimum binding energies were approximately 32, 19.5, and 14 meV, respectively. From Figs. 4b, 6b and 7b, it can be seen that the maximum exciton lifetimes were approximately 26, 196, and 870 ns, respectively.

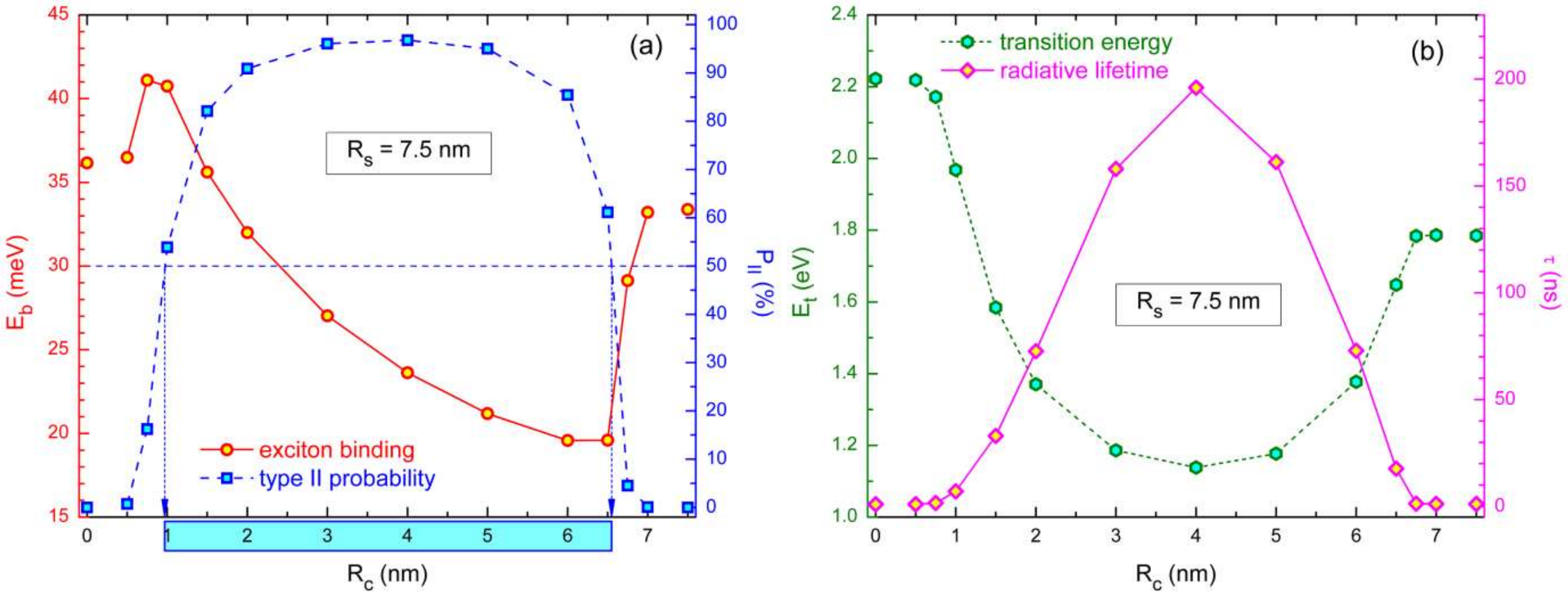

**Figure 6.** The same as Fig. 4, but for $R_s = 7.5$ nm.

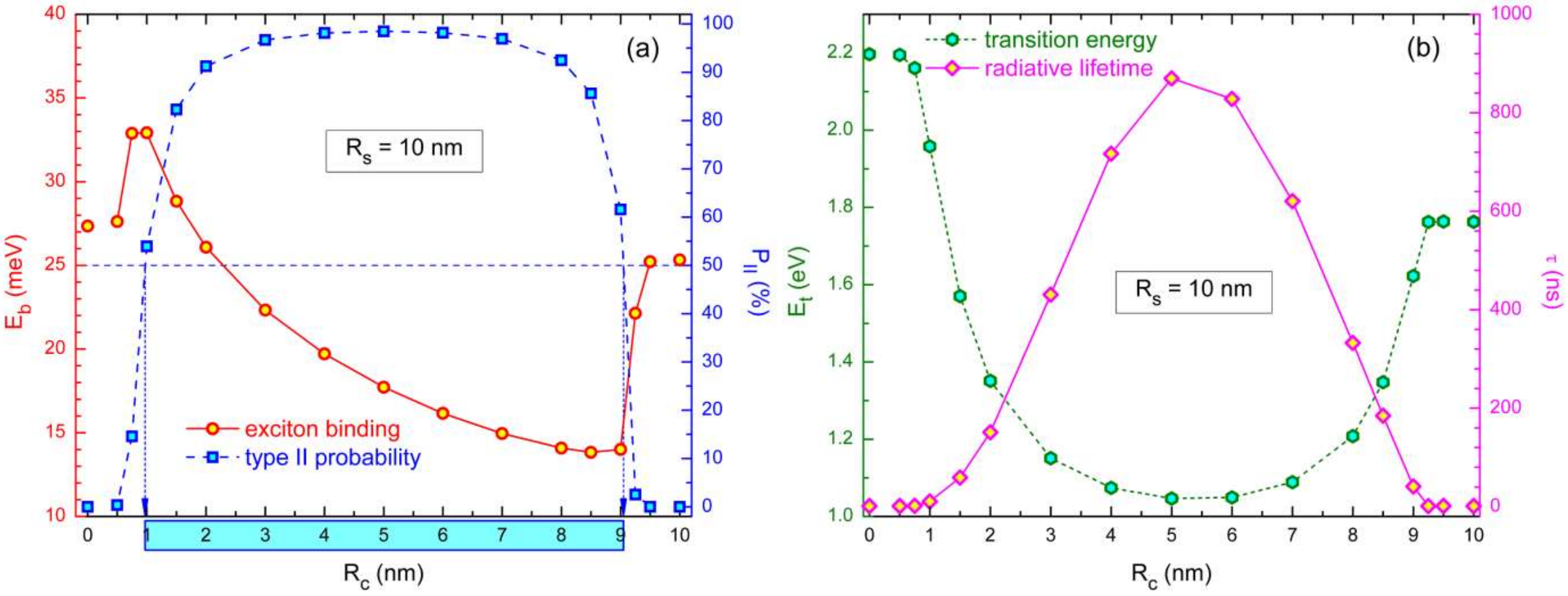

**Figure 7.** The same as Fig. 4, but for $R_s = 10$ nm.

The long calculation time specific to the self-consistent method can be a limiting factor for its wider applicability. Some technical clarifications on the resources and calculation time involved in obtaining the numerical results are possibly useful. We refer only to the costliest stage, namely the iterative axisymmetric 2-D FEM calculation using Eqs (6). For $R_s = 5, 7.5, 10$ nm, calculations were performed for 13, 14, and 17 values of the $R_c$ radius, totaling 52, 58, and 72 iterations, respectively, for each of the two particles. This corresponds to a total of 364 steps. The average duration of the calculation step was approximately 15 min, using a hardware configuration with $11^{th}$ Gen. Intel® Core™ i9-11900KF @ 3.50 GHz x 16 processor and 62.8 GB RAM memory. Consequently, the approximate total calculation time of the self-consistent iterative scheme was 91 hours.

Here, we return to the question of the range of values of the core radius for which the confinement can be considered as type-II. We used three different ways in which this range could be defined. As they are not perfectly equivalent, we raise the problem of the best choice. The values of the small (electron) and large (hole) critical radii corresponding to these three approaches are listed in Table IV. It is observed that the probabilistic one, that is, the most intuitive from a phenomenological point of view, is also the most restrictive according to the values in the table. This is the strong criterion that we recommend, even if it is more difficult to apply, because its meaning is unambiguous, and its more restrictive nature makes it less likely to generate erroneous interpretations, especially near the ends of the interval. However, its more precise application can be demanding in terms of calculation cost, as it would require a finer discretization of the range of $R_c$ values.

**Table IV.** Type-II confinement criteria compared.

| $R_s$ (nm) | $R_{c,e}^{cr}$ $(nm)$ | | | $R_{c,h}^{cr}$ $(nm)$ | | |
| --- | --- | --- | --- | --- | --- | --- |
| | Weak criterion | | Strong criterion | Weak criterion | | Strong criterion |
| | Semi-analytical (Eq. (A5)) | Based on energy inflections (Fig. 3) | Based on probabilities (Figs. 4a, 6a, 7a) | Semi-analytical (Eq. (A6)) | Based on energy inflections (Fig. 3) | Based on probabilities (Figs. 4a, 6a, 7a) |
| 5 | 0.76 | 0.72 | 0.97 | 4.20 | 4.25 | 4.05 |
| 7.5 | 0.74 | 0.72 | 0.97 | 6.72 | 6.75 | 6.55 |
| 10 | 0.73 | 0.72 | 0.97 | 9.23 | 9.25 | 9.05 |

According to the strong criterion applied to our results, the confinement is of type-II if $R_c \in (0.97; 4.05)$ nm for $R_s = 5$ nm, if $R_c \in (0.97; 6.55)$ nm for $R_s = 7.5$ nm, and if $R_c \in (0.97; 9.05)$ nm for $R_s = 10$ nm. However, we emphasize again that this aspect is not fundamentally important in numerical calculation models of the energies and wave functions of particles confined in core/shell structures. It is more a matter of the scrupulous meaning of terminology widely used in specialized literature.

## 4. Conclusions

Core/shell semiconductor QDs are particularly interesting because they can exhibit a considerable spatial separation of charge carriers in the conduction and valence bands. This particularity affects the physical quantities specific to the interaction between the electron and the hole, more precisely, on the excitonic binding energy and radiative lifetime. These quantities have a direct impact on the characteristic energy and time of the interband radiative transition; therefore, they implicitly influence the spectral properties of the optical emission of the nanostructure. The present study was aimed to achieve a double objective. On the one hand, it illustrated a self-consistent calculation method for the ground state energy of excitons confined in QDs. On the other hand, it studied how the geometry of the core/shell nanostructure, i.e. the ratio of the core radius to shell radius, influences the excitonic interaction. Special attention was paid to the practical criteria that determine type-II confinement, specific to the spatial separation of the electron in the core and the hole in the shell. Summarizing the observations made, the following aspects can be synthetically mentioned: a) the finite element calculation method in a self-consistent scheme allows the accurate determination of the excitonic binding energies; b) the self-consistency method is slower in convergence for stronger correlated electron-hole pairs; c) the energies of the electron decrease and of the hole increase with the increase of the core radius, for a given shell radius; this conclusion agrees with Fig. 2 and Fig. 3 from Ref. [21]; d) there is a range of core radii for which the electron is confined in the core and the hole in the shell, defined intuitively and objectively by a strong probabilistic criterion; e) the excitonic binding energy decreases with increasing core radius in the type-II confinement range, which is in agreement with Fig. 4 from Ref. [21]; f) the lifetime of the exciton shows a variation with a maximum, reached when the electron and the hole are maximally separated and minimally interacting; g) the binding energies typical of a larger shell radius are lower; this also agrees with Fig. 4 from Ref. [21]; h) the characteristic radiative transition times increase considerably with the shell radius of the dot; i) the transition energy shows a minimum, approximately at the same value of the core radius for which the recombination time shows a maximum; j) an accurate multi-step calculation is necessary and justified in situations with stronger correlation of the electron-hole pair, and unprofitable in terms of accuracy/computation time ratio in situations with weak correlation, where a one-step calculation can be sufficient. We expect these findings and conclusions to be helpful in experimental studies concerning the electronic and optical properties of type-II core/shell QDs and relevant for diverse biomedical, optoelectronic, photoconductive, and photovoltaic applications.

**Data availability:** The datasets used and/or analysed during the current study are available from the corresponding author on reasonable request.

**Conflict of Interest Declaration:** The authors declare that they have NO affiliations with or involvement in any organization or entity with any financial interest in the subject matter or materials discussed in this manuscript.

**Author Contributions:** AR and MK contributed to the design and implementation of the research. AR conceived the FEM models, MK performed the numerical calculations, and EF supervised the project. AR and EF contributed to the analysis of the results and to the writing of the manuscript.

## Appendix

Based on the semi-analytical solution for core-shell spherical quantum dots used in Ref. [26], we deduced here the transcendental equations to be solved for the energies $E_e^{(0)}$ and $E_h^{(0)}$ of the uncorrelated electron and hole, respectively. "Bound/unbound" refers to the core confinement of the electron and to the shell confinement of the hole.

For bound electron ($E_e^{(0)} < V_{0,e}$):

$$\frac{{m^*}_e^{CdSe}}{{m^*}_e^{ZnTe}} \frac{\frac{R_c}{\hbar}\sqrt{2{m^*}_e^{ZnTe}\left(V_{0,e}-E_e^{(0)}\right)}\coth\left(\frac{R_c-R_s}{\hbar}\sqrt{2{m^*}_e^{ZnTe}\left(V_{0,e}-E_e^{(0)}\right)}\right)-1}{\frac{R_c}{\hbar}\sqrt{2{m^*}_e^{CdSe}E_e^{(0)}}\cot\left(\frac{R_c}{\hbar}\sqrt{2{m^*}_e^{CdSe}E_e^{(0)}}\right)-1} = 1. \tag{A1}$$

For bound hole ($E_h^{(0)} < V_{0,h}$):

$$\frac{m^{*CdSe}_{h}}{m^{*ZnTe}_{h}} \frac{\frac{R_c}{\hbar}\sqrt{2m^{*ZnTe}_{h}E_h^{(0)}}\cot\left(\frac{R_c-R_s}{\hbar}\sqrt{2m^{*ZnTe}_{h}E_h^{(0)}}\right)-1}{\frac{R_c}{\hbar}\sqrt{2m^{*CdSe}_{h}\left(V_{0,h}-E_h^{(0)}\right)}\coth\left(\frac{R_c}{\hbar}\sqrt{2m^{*CdSe}_{h}\left(V_{0,h}-E_h^{(0)}\right)}\right)-1} = 1. \tag{A2}$$

For unbound electron ($E_e^{(0)} > V_{0,e}$):

$$\frac{m^{*CdSe}_{e}}{m^{*ZnTe}_{e}} \frac{\frac{R_c}{\hbar}\sqrt{2m^{*ZnTe}_{e}\left(E_e^{(0)}-V_{0,e}\right)}\cot\left(\frac{R_c-R_s}{\hbar}\sqrt{2m^{*ZnTe}_{e}\left(E_e^{(0)}-V_{0,e}\right)}\right)-1}{\frac{R_c}{\hbar}\sqrt{2m^{*CdSe}_{e}E_e^{(0)}}\cot\left(\frac{R_c}{\hbar}\sqrt{2m^{*CdSe}_{e}E_e^{(0)}}\right)-1} = 1. \tag{A3}$$

For unbound hole ($E_h^{(0)} > V_{0,h}$):

$$\frac{m^{*CdSe}_{h}}{m^{*ZnTe}_{h}} \frac{\frac{R_c}{\hbar}\sqrt{2m^{*ZnTe}_{h}E_h^{(0)}}\cot\left(\frac{R_c-R_s}{\hbar}\sqrt{2m^{*ZnTe}_{h}E_h^{(0)}}\right)-1}{\frac{R_c}{\hbar}\sqrt{2m^{*CdSe}_{h}\left(E_h^{(0)}-V_{0,h}\right)}\cot\left(\frac{R_c}{\hbar}\sqrt{2m^{*CdSe}_{h}\left(E_h^{(0)}-V_{0,h}\right)}\right)-1} = 1. \tag{A4}$$

If $E_e^{(0)} = V_{0,e}$, Eqs. (A1) and (A3) become the same expression, that is, a transcendental equation to be solved for the critical core radius of the electron, $R_{c,e}^{cr}$:

$$\frac{R_{c,e}^{cr}}{\hbar}\sqrt{2m^{*CdSe}_{e}V_{0,e}}\cot\left(\frac{R_{c,e}^{cr}}{\hbar}\sqrt{2m^{*CdSe}_{e}V_{0,e}}\right) - 1 = \frac{m^{*CdSe}_{e}}{m^{*ZnTe}_{e}}\frac{R_s}{R_{c,e}^{cr}-R_s}. \tag{A5}$$

Similarly, if $E_h^{(0)} = V_{0,h}$, Eqs. (A2) and (A4) become the same equation to be solved for the critical core radius of the hole, $R_{c,h}^{cr}$:

$$\frac{R_{c,h}^{cr}}{\hbar}\sqrt{2m^{*ZnTe}_{h}V_{0,h}}\cot\left(\frac{R_{c,h}^{cr}-R_s}{\hbar}\sqrt{2m^{*ZnTe}_{h}V_{0,h}}\right) - 1 = 0. \tag{A6}$$